\pdfoutput=1
\documentclass[a4paper,fleqn]{cas-sc}

\usepackage[numbers,sort&compress]{natbib}
\usepackage{graphicx}
\usepackage{amsmath,amssymb}
\usepackage{booktabs}
\usepackage[T1]{fontenc}
\usepackage{microtype}
\AtBeginDocument{\hypersetup{pdfauthor={Pawe\l{} Olejnik}}}

\begin{document}
\let\WriteBookmarks\relax
\def\floatpagepagefraction{1}
\def\textpagefraction{.001}

\shorttitle{When damping destabilizes in space}
\shortauthors{P. Olejnik}

\title[mode=title]{When damping destabilizes in space: volume preservation and homoclinic chaos in traveling beam profiles}

\author[1]{Pawe{\l} Olejnik}[
  orcid=0000-0002-3310-0951
]
\cormark[1]
\ead{pawel.olejnik@p.lodz.pl}

\credit{
  Conceptualization,
  Data curation,
  Formal analysis,
  Investigation,
  Methodology,
  Project administration,
  Software,
  Validation,
  Visualization,
  Writing -- original draft,
  Writing -- review and editing
}

\affiliation[1]{
  organization={Department of Automation, Biomechanics and Mechatronics,
      Lodz University of Technology},
  addressline={1/15 Stefanowski Street},
  city={Lodz},
  postcode={90-537},
  country={Poland}
}

\cortext[cor1]{Corresponding author.}

\begin{abstract}
Viscous resistance dissipates energy in time, yet it destabilizes spatial modes of a beam profile that travels with a distributed harmonic load. We study this inverse effect for an Euler--Bernoulli beam on a softening foundation, a mechanical model shared by railway tracks on soft soil, gun tubes, launcher rails, floating ice and composite beams. In the frame moving with the load, damping breaks the spatial reversibility of the profile equation while preserving phase-space volume, so the same resistance that removes energy in time creates spatial growth. Transport between the two periodically loaded foundation states opens and closes through heteroclinic tangencies, which organize a speed--load--damping map covering both weakly and moderately damped structures. Computer-assisted proofs establish transverse homoclinic profiles at positive damping, for a nominal carbon-nanotube composite beam and for a moderately damped reference point; the resulting horseshoes give homoclinic chaos of the traveling shapes. Complete profiles locked to the same load are coded by sequences of localized defects and waits, and appear as defect trains, aperiodic defect sequences, sensitivity to the entry state and exponential growth of distinguishable shapes. Damping bounds this spatial chaos: it persists up to the fold of the homoclinic family, just below the damping at which front transport opens.
\end{abstract}


\maketitle

\section{Physical question and contribution}\label{sec:1}

A long beam under a moving distributed load can develop a shape that travels rigidly with that load. Its far field can be periodic, while a localized part passes between distinct foundation states and returns. The spatial phase-space interpretation of structural localization and chaos has its classical mechanical foundations in Hunt, Bolt and Thompson \cite{HuntBoltThompson1989} and Thompson and Virgin \cite{ThompsonVirgin1988}. The question is how many traveling shapes fit the same load, which spatial connections organize them, and how resistance changes that organization.

\begin{figure}[pos=!tbp]
\centering
\includegraphics[width=\textwidth,height=0.80\textheight,keepaspectratio]{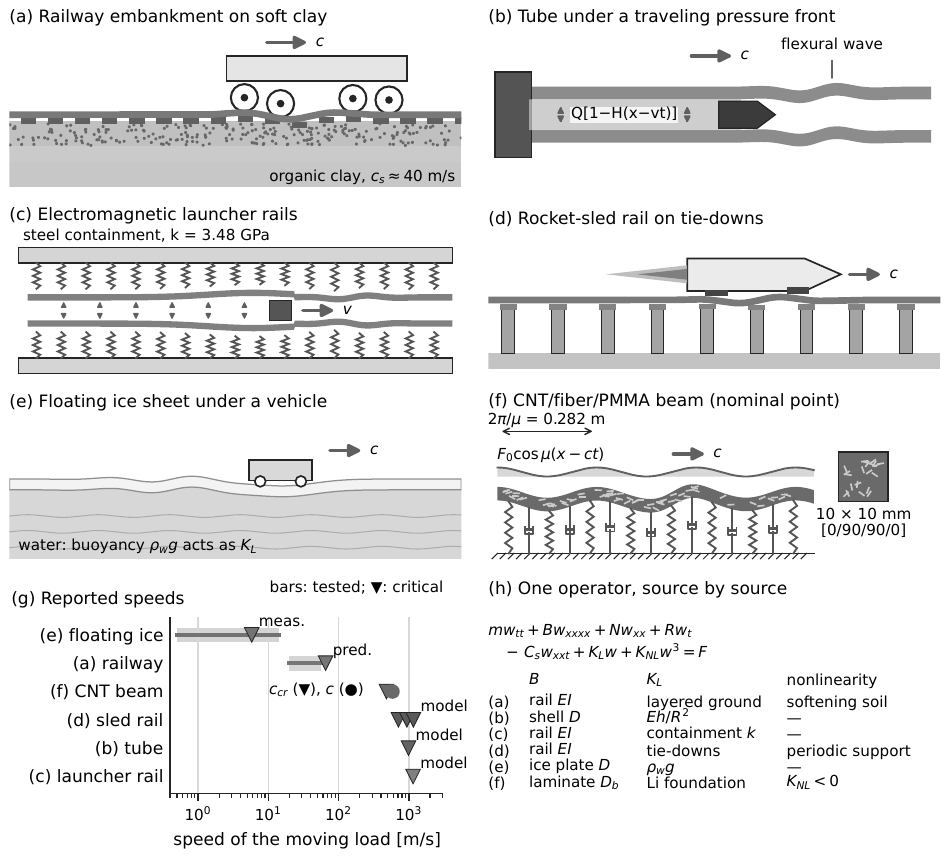}
\caption{Long slender structures that share the beam--foundation operator of Sec.~\ref{sec:2}: (a) railway embankment, (b) tube, (c) launcher rails, (d) rocket-sled rail, (e) floating ice, (f) CNT/fiber/PMMA beam at the nominal point of Theorem 3; (g) speeds reported by the sources; (h) source models and the coefficients of the operator.}\label{fig:1}
\end{figure}

Figure~\ref{fig:1} anchors the beam--foundation operator in six classes of long structures. On the Ledsgård railway line over soft clay, X2000 tests ran at 70--202 km/h and the peak response was predicted at 235 km/h; strain-dependent modulus reduction of the ground softens the support \cite{MadshusKaynia2000,Shih2017}. A tube under a traveling pressure front obeys $D w_{xxxx}+(Eh/R^2)w+\rho h w_{tt}=Q[1-H(x-vt)]$, so hoop stiffness acts as the foundation; the model critical speed is 987 m/s and tests ran at 968 and 999 m/s \cite{Simkins1989,Beltman1999}. An electromagnetic launcher rail, $m w_{tt}+EI w_{xxxx}+kw=q[1-H(x-Vt)]$, rests on the stiffness of its containment, with model critical speed 1148 m/s \cite{Tzeng2001,Tzeng2003}.

A rocket-sled rail on periodic tie-downs 1.32 m apart has model critical speeds 710, 936 and 1158 m/s, and rail fractures were observed near 1158 m/s \cite{Lamb2000}. Floating ice rests on buoyancy, with a measured critical speed of 5.8 m/s \cite{Takizawa1988,Eyre1977}. The CNT/fiber/PMMA beam on a softening foundation \cite{LiDingHozuri2023} carries the nominal point of Theorem 3. The reported critical speeds span the mechanical scales of panel (g), and panel (h) maps each source model onto the coefficients of Sec.~\ref{sec:2}.

Damping enters this problem in two complementary ways. In the field equation, viscous resistance removes mechanical energy. In the traveling-profile equation, the same term breaks spatial reversibility, splits unit-modulus Floquet pairs and contributes positively to an indefinite spatial balance, while the profile flow preserves volume. Damping therefore reorganizes the spatial invariant manifolds without introducing spatial attraction, and the organization of profiles becomes a question of manifold geometry. This work continues the beam reduction, spatial balance and local weak-damping analysis of Olejnik and Iqbal \cite{Companion} and extends it to complete traveling profiles.

Homoclinic beam profiles and their multiplicity have an established literature. Higher-order spatial models are organized by Peletier and Troy \cite{PeletierTroy2001}; front-mediated localization and snaking by Beck et al. \cite{Beck2009Snakes}. Buffoni, Champneys and Toland analyzed a plethora of homoclinic orbits in a Hamiltonian fourth-order equation \cite{Buffoni1996}. Cellular buckling and solitary-wave calculations connect localized beam states with spatial organization \cite{Hunt2000Cellular,ChampneysMcKennaZegeling2000}. Computer-assisted existence proofs for beam and suspension-bridge waves precede the present work \cite{Breuer2006,Berg2018}, and rigorous connections between heteroclinic loops and homoclinic snaking are available for reversible systems \cite{BergDuchesneLessard2026}. Table~\ref{tab:1} locates the present problem among these strands and moving-load mechanics.

\begin{table}[pos=!tbp]
\centering
\footnotesize
\setlength{\tabcolsep}{3pt}
\fontsize{8.5}{10}\selectfont
\caption{Positioning of the present work.}\label{tab:1}
\begin{tabular}{@{}p{33mm} p{16mm} p{21mm} p{9mm} p{15mm} p{14mm} p{21mm} p{19mm}@{}}
\toprule
\raggedright\textbf{Work} & \raggedright\textbf{B} & \raggedright\textbf{L} & \raggedright\textbf{F} & \raggedright\textbf{D} & \raggedright\textbf{V} & \raggedright\textbf{O} & \raggedright\textbf{P} \tabularnewline
\midrule
\raggedright Buffoni et al. 1996 \cite{Buffoni1996} & \raggedright yes & \raggedright --- & \raggedright --- & \raggedright --- & \raggedright --- & \raggedright homoclinics & \raggedright analytical \tabularnewline
\raggedright Hunt et al. 2000 \cite{Hunt2000Cellular} & \raggedright yes & \raggedright --- & \raggedright --- & \raggedright --- & \raggedright --- & \raggedright localization & \raggedright numerical / theory \tabularnewline
\raggedright van den Berg et al. 2001 \cite{Berg2001} & \raggedright fourth-order PDE & \raggedright --- & \raggedright --- & \raggedright wave speed & \raggedright yes & \raggedright fronts & \raggedright analytical \tabularnewline
\raggedright Breuer et al. 2006 \cite{Breuer2006} & \raggedright yes & \raggedright --- & \raggedright --- & \raggedright --- & \raggedright --- & \raggedright multiple waves & \raggedright CAP \tabularnewline
\raggedright Li et al. 2008 \cite{Li2008Chaos} & \raggedright yes & \raggedright --- & \raggedright --- & \raggedright temporal & \raggedright --- & \raggedright temporal chaos & \raggedright Galerkin / Melnikov \tabularnewline
\raggedright Burke et al. 2009 \cite{Burke2009} & \raggedright SH model & \raggedright --- & \raggedright --- & \raggedright odd derivatives & \raggedright --- & \raggedright localized states & \raggedright numerical \tabularnewline
\raggedright van den Berg et al. 2018 \cite{Berg2018} & \raggedright bridge & \raggedright --- & \raggedright --- & \raggedright --- & \raggedright --- & \raggedright homoclinic family & \raggedright CAP \tabularnewline
\raggedright Metrikine--Dieterman; Fărăgău et al. \cite{Metrikine1997,Faragau2025} & \raggedright yes & \raggedright moving interaction & \raggedright --- & \raggedright temporal & \raggedright --- & \raggedright wave instability & \raggedright analysis / numerical \tabularnewline
\raggedright Froio et al. 2017 \cite{Froio2017} & \raggedright yes & \raggedright concentrated harmonic & \raggedright --- & \raggedright temporal & \raggedright --- & \raggedright critical velocities & \raggedright numerical \tabularnewline
\raggedright Abramian et al. 2025/26 \cite{Abramian2025,Abramian2026} & \raggedright yes & \raggedright localized force & \raggedright --- & \raggedright $w_t$; KV & \raggedright yes for $w_t$ & \raggedright localized waves & \raggedright analysis; approx. \tabularnewline
\raggedright Michelson 1986 \cite{Michelson1986} & \raggedright KS model & \raggedright --- & \raggedright --- & \raggedright --- & \raggedright VP with reversal & \raggedright spatial dynamics & \raggedright KAM; numerical \tabularnewline
\raggedright Present work & \raggedright yes & \raggedright yes & \raggedright yes & \raggedright yes & \raggedright yes & \raggedright tangency / spatial homoclinic chaos & \raggedright analytical / numerical / CAP \tabularnewline
\bottomrule
\end{tabular}
\par\smallskip\parbox{\linewidth}{\footnotesize B: mechanical beam; L: distributed traveling harmonic load; F: forced periodic far field; D: mechanical damping breaking spatial reversal; V: volume preservation with broken reversal; O: principal object; P: proof status; ---: outside the reported setup; CAP: computer-assisted proof.}
\end{table}

The present combination consists of a mechanical displacement resistance, a distributed traveling harmonic load, forced periodic far fields, volume-preserving broken reversibility and a computer-assisted homoclinic proof at positive damping. Fourth-order parabolic fronts already exhibit the underlying volume-preserving first-derivative structure \cite{Berg2001}. Abramian et al. include displacement and Kelvin--Voigt resistance for localized moving loads; their displacement case shares the volume-preserving spatial structure \cite{Abramian2025,Abramian2026}. Li et al. study temporal chaos through a modal approximation \cite{Li2008Chaos}; here the chaos is spatial and concerns the traveling shapes themselves.

The contributions follow a single chain from mechanics to spatial organization:

\begin{enumerate}
\item \textbf{Exact structure} (Sec.~\ref{sec:3}). The moving-frame reduction yields the volume law, a spatial balance, the symmetries and a Floquet splitting formula that explains why damping destabilizes in space.
\item \textbf{Transport geometry} (Sec.~\ref{sec:4}). Quadratic heteroclinic tangencies open and close transport between the foundation states with a square-root law, and form a load--speed--damping map on which the structures of Fig.~\ref{fig:1} are placed; the mechanism persists under constitutive, detuning and gradient-damping changes.
\item \textbf{Homoclinic chaos of traveling shapes} (Sec.~\ref{sec:5}). Computer-assisted proofs at two parameter points give transverse homoclinic profiles and horseshoes. The coding of complete profiles appears as defect trains, aperiodic sequences, shape sensitivity and growth of distinguishable shapes, and the homoclinic fold fixes the damping boundary of this chaos for the family of the proof.
\end{enumerate}

\begin{figure}[pos=!tbp]
\centering
\includegraphics[width=\textwidth,height=0.43\textheight,keepaspectratio]{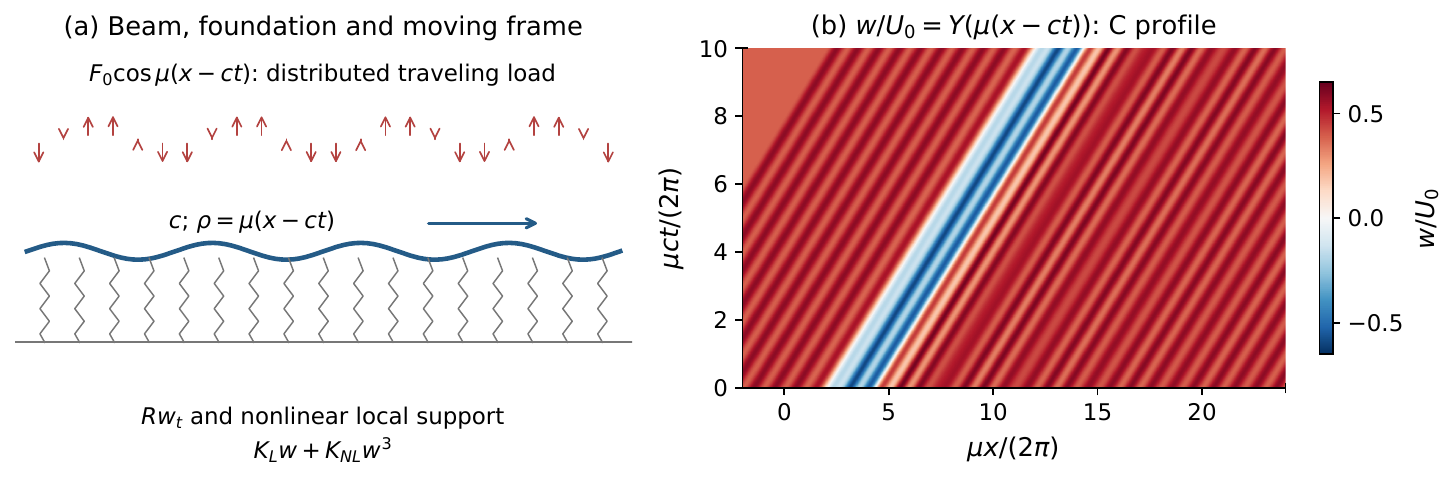}
\caption{The beam, nonlinear foundation and distributed harmonic load in the moving frame (schematic), followed by a space--time reconstruction of the profile at the point C. The defect (the inclined band in panel (b)) and its oscillatory far field travel together with the load.}\label{fig:2}
\end{figure}

\section{Mechanical model and the moving frame}\label{sec:2}

\subsection{From the field equation to the profile equation}\label{sec:2.1}

The beam--foundation problem under moving loading has a classical steady-state formulation \cite{Kenney1954}, with early nonlinear effects studied by Steele \cite{Steele1967} and nonlinear viscoelastic and moving-coordinate treatments in \cite{Kargarnovin2005,NguyenDuhamel2008,Sun2003LineLoads}. Let $B=EI$ denote flexural rigidity, $m$ mass per length, $N$ the axial-force coefficient and $K_L>0$, $K_{NL}<0$ the softening foundation coefficients. Displacement resistance $R\ge0$ and gradient resistance $C_s\ge0$ give
\[
m w_{tt}+B w_{xxxx}+N w_{xx}+R w_t-C_s w_{xxt}+K_Lw+K_{NL}w^3=F_0\cos\mu(x-ct).
\]

Multiplication by $w_t$ gives the temporal energy law
\[
\frac{dE}{dt}=-\int\left(Rw_t^2+C_s w_{xt}^2\right)dx
+\int F_0\cos\mu(x-ct)w_t\,dx,
\]
so both resistances dissipate in time. In the moving coordinate (Fig.~\ref{fig:2})
\[
w(x,t)=U_0Y(\rho),\qquad \rho=\mu(x-ct),\qquad U_0=2\sqrt{K_L/|K_{NL}|},
\]
the traveling profiles satisfy
\[
Y^{(4)}+\gamma Y^{(3)}+P Y''-\alpha_2Y'+aY-4aY^3=aq\cos\rho,
\]
\[
a=\frac{K_L}{B\mu^4},\quad P=\frac{N+mc^2}{B\mu^2},\quad
\alpha_2=\frac{Rc}{B\mu^3},\quad
\gamma=\frac{C_sc}{B\mu},\quad
q=\frac{F_0}{K_LU_0}.
\]

The foundation force vanishes at $Y=\pm1/2$, which define the two foundation states. The principal path $N=0$, $P=1+a$ lets the load travel at the free-wave phase speed of its own wavenumber. Relative to the minimum phase speed of the straight Winkler beam,
\[
c_{\rm cr}=\left(4BK_L/m^2\right)^{1/4},\quad
\frac{c}{c_{\rm cr}}=\sqrt{\frac{1+a}{2\sqrt a}},\quad
\zeta=\frac{\alpha_2}{2(1+a)},
\]
where $\zeta$ is the temporal damping ratio $R/(2m\omega_0)$ of the load wave, $\omega_0=c\mu$. With gradient resistance the wave-normalized damping is $(\alpha_2+\gamma)/[2(1+a)]$, and $r=\gamma/\alpha_2=C_s\mu^2/R$ compares the two resistances at the load wavelength. Critical-speed amplification is a central issue for railway lines on soft ground \cite{MadshusKaynia2000,Dimitrovova2016}; concentrated moving loads are studied in \cite{Froio2017,Froio2018}, whereas the forcing here is distributed and periodic in the moving frame.

\subsection{Reference points and foundation states}\label{sec:2.2}

Two exact parameter points carry the mathematical statements of Sec.~\ref{sec:5}. The nominal point describes a multiscale CNT/fiber/PMMA laminate on the softening foundation law of Li et al. \cite{LiDingHozuri2023}, with $B\simeq86.67$ N m$^2$, $m=0.145$ kg/m, $K_L=3.2\times10^6$ N/m$^2$ and $U_0=0.01$ m. The point C lies in the several-percent damping regime of the same family. Table~\ref{tab:2} lists both.

\begin{table}[pos=!tbp]
\centering
\footnotesize
\setlength{\tabcolsep}{3pt}
\caption{Mechanical groups at the two reference points; exact nominal values in Theorem 3.}\label{tab:2}
\begin{tabular}{@{}p{18mm} p{34mm} p{43mm} p{23mm} p{27mm}@{}}
\toprule
\raggedright\textbf{Symbol} & \raggedright\textbf{Definition} & \raggedright\textbf{Physical meaning} & \raggedright\textbf{Nominal CNT} & \raggedright\textbf{C} \tabularnewline
\midrule
\raggedright $a$ & \raggedright $K_L/(B\mu^4)$ & \raggedright foundation / bending stiffness & \raggedright 0.1498 & \raggedright 3/10 \tabularnewline
\raggedright $P$ & \raggedright $(N+mc^2)/(B\mu^2)$ & \raggedright inertia and axial force & \raggedright 1.1498 & \raggedright 13/10 \tabularnewline
\raggedright $\alpha_2$ & \raggedright $Rc/(B\mu^3)$ & \raggedright displacement resistance & \raggedright 0.00169 & \raggedright 1/10 \tabularnewline
\raggedright $q$ & \raggedright $F_0/(K_LU_0)$ & \raggedright load / foundation scale & \raggedright 0.0266 & \raggedright 1119/4000 \tabularnewline
\raggedright $\zeta$ & \raggedright $\alpha_2/[2(1+a)]$ & \raggedright damping of the load wave & \raggedright 0.0736\% & \raggedright $1/26\simeq3.85\%$ \tabularnewline
\raggedright $c/c_{\rm cr}$ & \raggedright $\sqrt{(1+a)/(2\sqrt a)}$ & \raggedright supercriticality & \raggedright 1.22 & \raggedright 1.09 \tabularnewline
\bottomrule
\end{tabular}
\end{table}

\begin{figure}[pos=!tbp]
\centering
\includegraphics[width=\textwidth,height=0.43\textheight,keepaspectratio]{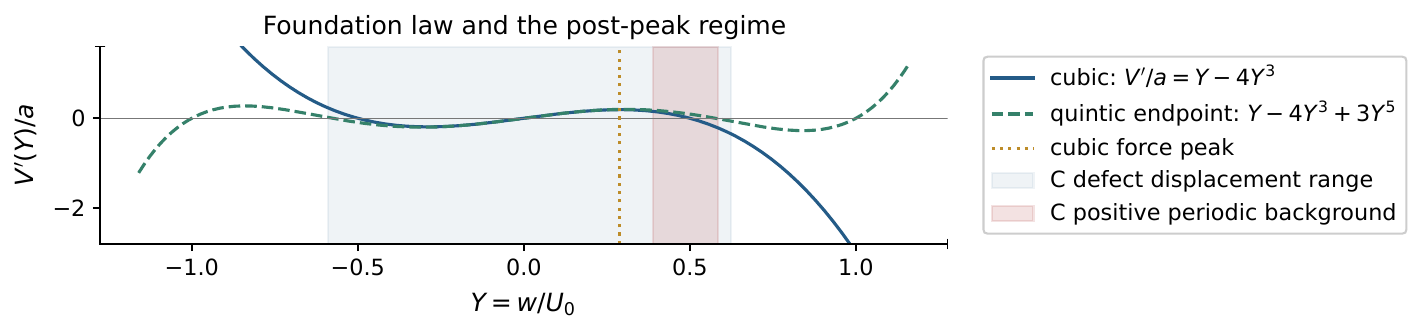}
\caption{Foundation forces for the cubic model and the quintic regularization of Sec.~\ref{sec:4.3}. Shading locates the periodic C far field and the displacement range of its localized defect; the vertical line marks the positive cubic force peak.}\label{fig:3}
\end{figure}

The cubic law has its force peak at $|Y|=1/(2\sqrt3)$; the C periodic far field lies between about 0.39 and 0.58 and therefore occupies the post-peak, softened branch, while its localized defect crosses toward the negative state before returning (Fig.~\ref{fig:3}). A heteroclinic profile joins $Y_+$ to $Y_-$: mechanically, a traveling front between two periodically loaded foundation states. A homoclinic profile returns to the same far field and forms a localized defect relative to it.

\subsection{One equation for a class of structures}\label{sec:2.3}

To realize a point $(a,q,\alpha_2,\gamma)$ on the principal path, choose positive $B,m,\mu,U_0$ and set
\[
\begin{gathered}
K_L=aB\mu^4,\quad K_{NL}=-4K_L/U_0^2,\quad F_0=qK_LU_0,\\
c=\mu\sqrt{B/m}\sqrt{1+a},\quad R=\alpha_2B\mu^3/c,\quad C_s=\gamma B\mu/c.
\end{gathered}
\]

These relations preserve the profile equation, while $U_0$ and $2\pi/\mu$ fix displacement and length. In the thin-tube limit \cite{Simkins1989,Beltman1999}, $B=Eh^3/[12(1-\nu^2)]$, $m=\rho h$ and $K_L=Eh/R^2$; for the launcher rail \cite{Tzeng2001,Tzeng2003}, $B=EI$ and $K_L=k$. Both reproduce exactly the source critical speeds $c_{\rm cr}=(4BK_L/m^2)^{1/4}$, so the shared linear operator fixes the speed scale mechanically. Railway and composite supports add softening \cite{Shih2017,LiDingHozuri2023}; periodic tie-downs \cite{Lamb2000} and water inertia under ice \cite{Takizawa1988,Eyre1977} extend the supporting medium.

On the principal path the speed ratio fixes the foundation parameter: $\sqrt a=s^2-\sqrt{s^4-1}$ with $s=c/c_{\rm cr}\ge1$. The nominal CNT beam, $s\simeq1.22$, returns $a\simeq0.15$, and the computed columns $a=0.09$--$0.5$ correspond to $s=1.03$--$1.35$, the interval occupied by the supercritical source tests (Sec.~\ref{sec:4.2}). Because the equation is dimensionless, each threshold applies to every member of the class with the same $(a,q,\zeta)$ and a softening support.

\section{Exact structure and the inverse effect of damping}\label{sec:3}

\subsection{Volume, balance and symmetry}\label{sec:3.1}

\textbf{Theorem 1 (analytical).} For the real equation $Y^{(4)}+\gamma Y^{(3)}+P Y''-\alpha_2Y'+V'(Y)=f(\rho)$, with constant coefficients, $V\in C^2$ and continuous periodic forcing, the profile flow has divergence $-\gamma$ and the period map satisfies $\det D\mathcal P=e^{-\gamma T}$. The functions $J=Y'Y^{(3)}-\tfrac12(Y'')^2+\tfrac P2(Y')^2+V(Y)$ and $\widetilde J=J+\gamma Y'Y''$ satisfy the exact identity $\widetilde J'=\alpha_2(Y')^2+\gamma(Y'')^2+f(\rho)Y'$.

\textbf{Proof.} In $X=(Y,Y',Y'',Y^{(3)})$ only the last component contributes to the trace of the Jacobian, giving $-\gamma$; Liouville's formula gives the determinant. Differentiating $J$ leaves $Y'[Y^{(4)}+PY''+V'(Y)]$, and adding the derivative of $\gamma Y'Y''$ proves the balance.

Displacement resistance therefore preserves spatial volume: no open region of profiles is contracted, and convergence occurs only along stable manifolds. The balance $J$ is indefinite and differs from the temporal energy $E$; damping enters its derivative with a positive sign because a traveling profile converts $w_t$ into $-cU_0\mu Y'$. The same spatial work occurs in fourth-order traveling fronts \cite{Berg2001}.

For odd $V'$ and $f(\rho)=aq\cos\rho$ the half-period symmetry $H(X)=-\Phi_{0\to\pi}(X)$, with $\mathcal P=H\circ H$, survives both resistances and exchanges $Y_+$ and $Y_-$ together with their invariant manifolds. Spatial reversal $\rho\mapsto-\rho$ changes $(\alpha_2,\gamma)$ into $(-\alpha_2,-\gamma)$, so positive resistance breaks reversal while retaining the half-period symmetry \cite{LambRoberts1998}.

\subsection{Why damping destabilizes in space}\label{sec:3.2}

\textbf{Proposition 1 (analytical).} Let $V\in C^3$ and let a real $T$-periodic profile continue differentiably in $\alpha_2$ along $\gamma=r\alpha_2$. At zero damping assume an isolated simple multiplier $\nu_0$ on the unit circle, distinct from $\pm1$, with complex Floquet solution $\eta$ and $\kappa_0=\operatorname{Im}(\bar\eta\eta^{(3)}-\bar\eta'\eta''+P\bar\eta\eta')\ne0$. Then $\partial_{\alpha_2}\log|\nu|\,\big|_0=(I_1-rI_3)/(2\kappa_0)$, where $I_j=\int_0^T\operatorname{Im}(\bar\eta\eta^{(j)})\,d\rho$, $j=1,3$.

\textbf{Proof.} In the variational equation the real coefficient $V''(Y)$ cancels from the imaginary Lagrange identity, $\kappa'=\alpha_2\operatorname{Im}(\bar\eta\eta')-\gamma\operatorname{Im}(\bar\eta\eta^{(3)})$. At zero damping $\kappa$ is constant, and Floquet periodicity gives $\kappa(T)=|\nu|^2\kappa(0)$. Integrating over one period and differentiating at zero damping proves the formula.

A positive quotient sends the pair outside the unit circle and makes the spatial periodic profile unstable: the same resistance that dissipates energy in time creates spatial growth. The signature $\kappa_0$ decides the direction, in the spirit of dissipation-induced instability in Hamiltonian mechanics \cite{Bloch1994,KrechetnikovMarsden2007,MacKay1991} and of destabilizing dissipation in wave trains \cite{BridgesDias2007}; weak-dissipation parametric resonance \cite{MailybaevSeyranian2001} and forced--damped periodic responses \cite{CenedeseHaller2020} supply periodic precedents.

\begin{table}[pos=!tbp]
\centering
\footnotesize
\setlength{\tabcolsep}{3pt}
\caption{The two central conjugate pairs at the nominal undamped point: signature and splitting slope $\partial_{\alpha_2}\log|\nu|$ along $\gamma=r\alpha_2$.}\label{tab:3}
\begin{tabular}{@{}p{14mm} p{28mm} p{25mm} p{30mm} p{22mm} p{23mm}@{}}
\toprule
\raggedright\textbf{Mode} & \raggedright\textbf{$\nu_0$} & \raggedright\textbf{sign $\kappa_0$} & \raggedright\textbf{$r=0$} & \raggedright\textbf{$r=1$} & \raggedright\textbf{$r=10$} \tabularnewline
\midrule
\raggedright slow & \raggedright $-0.46+0.89i$ & \raggedright $+$ & \raggedright $+3.35$ & \raggedright $+3.71$ & \raggedright $+6.92$ \tabularnewline
\raggedright fast & \raggedright $0.99+0.12i$ & \raggedright $-$ & \raggedright $-3.35$ & \raggedright $-6.85$ & \raggedright $-38.3$ \tabularnewline
\bottomrule
\end{tabular}
\end{table}

\begin{figure}[pos=!tbp]
\centering
\includegraphics[width=\textwidth,height=0.43\textheight,keepaspectratio]{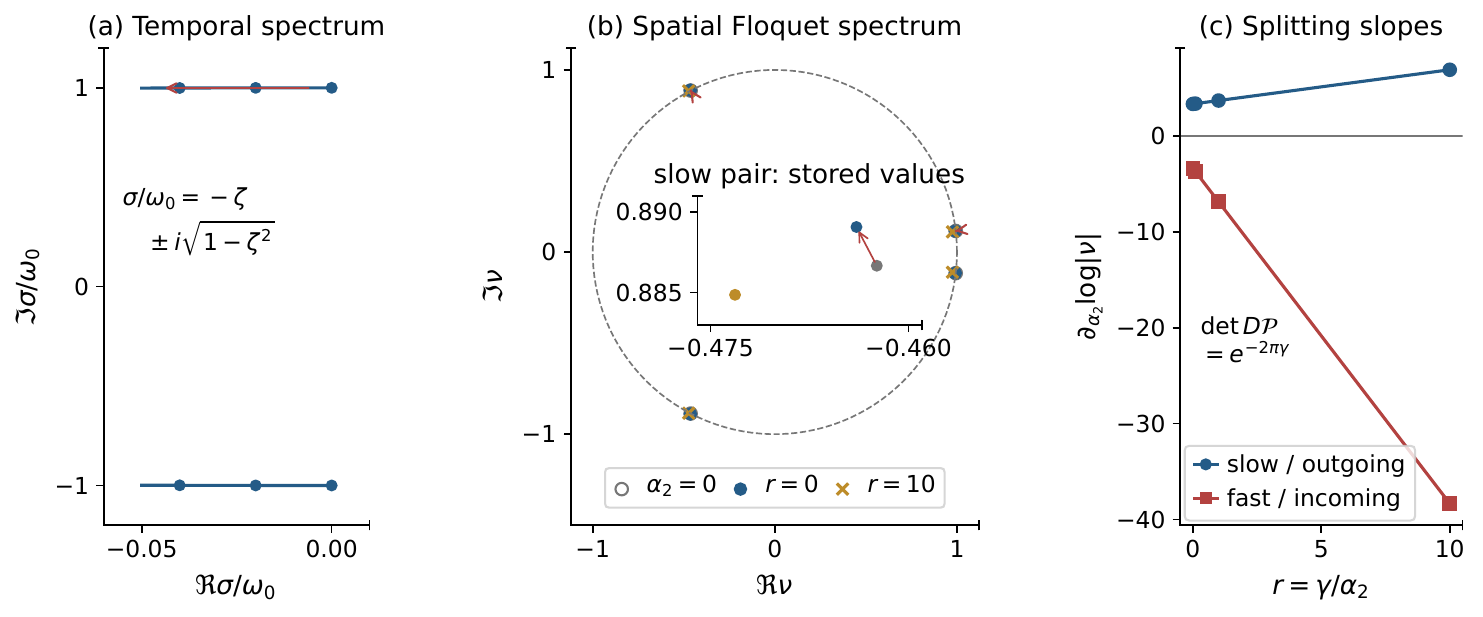}
\caption{The inverse effect of the same constitutive resistance. (a) Temporal eigenvalues of the linear straight beam at the forcing wavenumber, normalized by its undamped frequency. (b) Spatial Floquet multipliers of the nonlinear central periodic profile at the nominal parameters: zero damping and half-threshold points on rays $r=0$ and $r=10$. (c) Splitting slopes along gradient-damping rays. The determinant law holds for the full four-dimensional map.}\label{fig:4}
\end{figure}

The signature decides the direction (Table~\ref{tab:3}): the slow pair, with positive $\kappa_0$, moves outward while the fast pair moves inward, and the four log-modulus slopes sum to zero, as volume preservation requires; along a gradient-damping ray the sum is $-2\pi r$, the contraction rate of Theorem 1. Figure~\ref{fig:4} places this spatial effect beside the temporal eigenvalues of the straight beam.

\section{Transport between foundation states}\label{sec:4}

\subsection{Tangency and the square-root law}\label{sec:4.1}

For positive damping the far fields $Y_\pm$ have one unstable and three stable directions. Parameterize a fundamental segment of $W^u(Y_+)$ by a label $u$ and express its arrival near $Y_-$ in fixed coordinates $(v,s)$. If $W^s(Y_-)$ is the graph $v=h_s(s)$, the signed gap
\[
g(u,\alpha_2)=v(u,\alpha_2)-h_s(s(u,\alpha_2))
\]
vanishes exactly at front profiles. Codimension-one splitting functions for volume-preserving maps also admit Melnikov formulations \cite{LomeliMeiss2000}. At a quadratic tangency, $g=g_u=0$ with $g_{uu}g_{\alpha_2}\ne0$. With $d=\alpha_{2c}-\alpha_2$, the window of labels that cross between the foundation states has width
\[
\Delta u=C_0\sqrt d+O(d),\qquad
C_0=2\sqrt{2g_{\alpha_2}/g_{uu}}.
\]

Transport therefore opens below a threshold damping $\alpha_{2c}$ and closes with a universal square-root law; $C_0$ is invariant under smooth nonzero rescaling of $g$. At the nominal point the threshold is $\zeta_c\simeq0.0737\%$, just above the proof value $0.0736\%$; at the load and stiffness of C it is $\zeta_c\simeq5.00\%$, above the proof value $\zeta=3.85\%$. Both proved profiles therefore lie inside the transport window.

\subsection{The speed--load--damping map}\label{sec:4.2}

\begin{figure}[pos=!tbp]
\centering
\includegraphics[width=\textwidth,height=0.40\textheight,keepaspectratio]{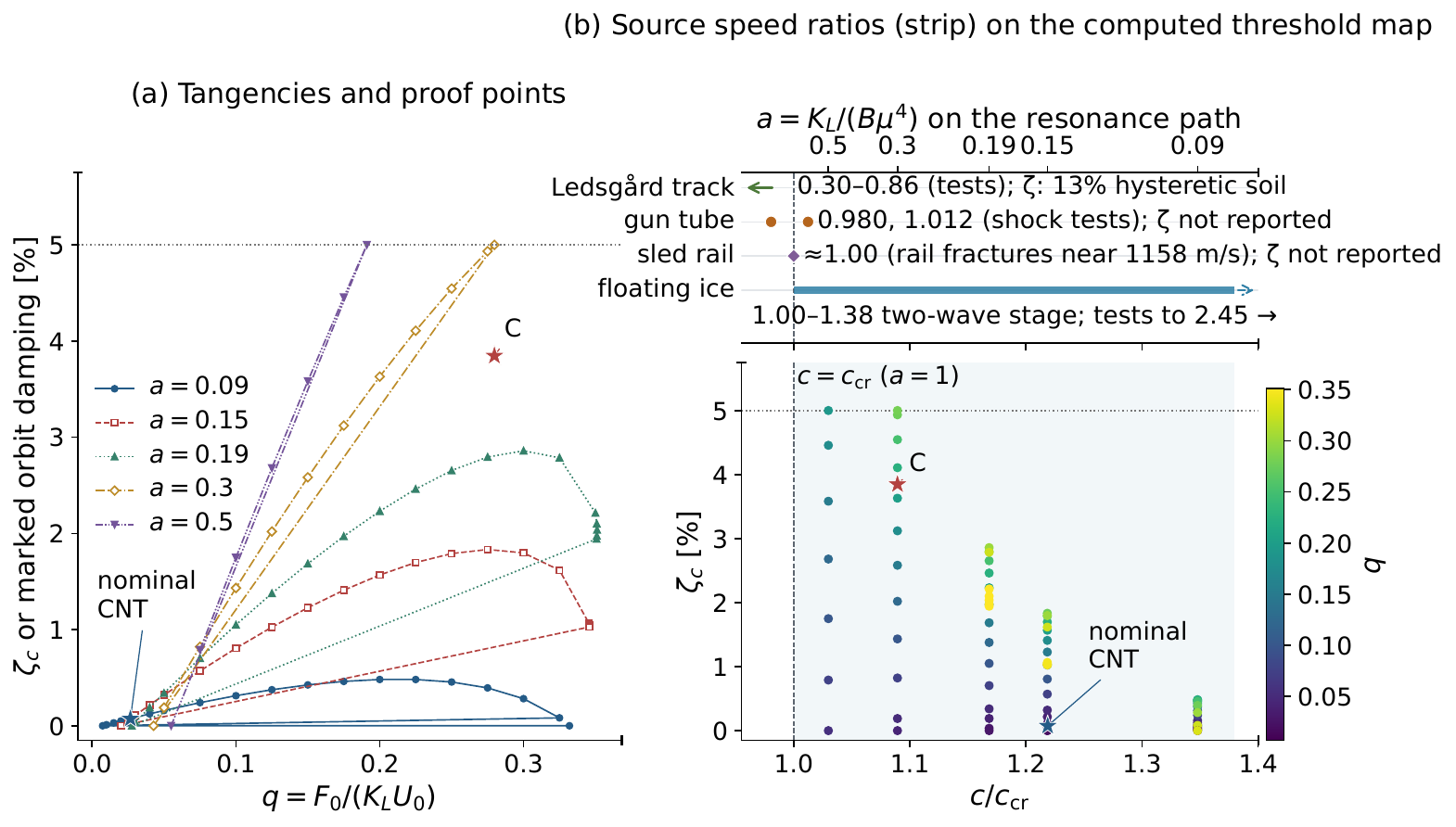}
\caption{Front thresholds in load--damping (a) and speed--damping (b) coordinates; shading in (b) gives the normalized load (color bar), stars mark the two proof points and the line marks 5\% damping. The strip above (b) places the source speed ratios of Fig.~\ref{fig:1} on the same axis, with $a$ on the upper scale.}\label{fig:5}
\end{figure}

Continuing the tangency in load and damping for $a=0.09,0.15,0.19,0.3,0.5$ produces Fig.~\ref{fig:5}. The largest threshold damping is about 0.48\% at $a=0.09$, 1.83\% at $a=0.15$ and 2.86\% at $a=0.19$; at $a=0.3$ and 0.5 the threshold reaches 5\%. Smaller $a$ thus corresponds to a larger speed excess and, on these branches, smaller threshold damping. The same diagram connects the weakly damped nominal CNT beam with a several-percent regime. The strip above Fig.~\ref{fig:5}(b) shares its speed axis and places each structure of Fig.~\ref{fig:1} at the speed ratio reported by its own source: Ledsgård tests below 0.9, the gun tube and the sled rail near 1, and floating ice from 1 upward. The sources report no wave-normalized viscous damping (the Ledsgård 13\% is hysteretic soil damping), so they appear in the strip rather than as points in the damping plane.

\subsection{Persistence of the mechanism}\label{sec:4.3}

The transport mechanism persists under three constitutive and kinematic changes,
\[
V'_{\rm asym}(Y)=aY+3\epsilon aY^2-4aY^3,\qquad V'_{\rm quint}(Y)=aY-4aY^3+3\epsilon aY^5,\qquad P_{\rm detune}=1+a+\epsilon.
\]

\begin{figure}[pos=!tbp]
\centering
\includegraphics[width=\textwidth,height=0.43\textheight,keepaspectratio]{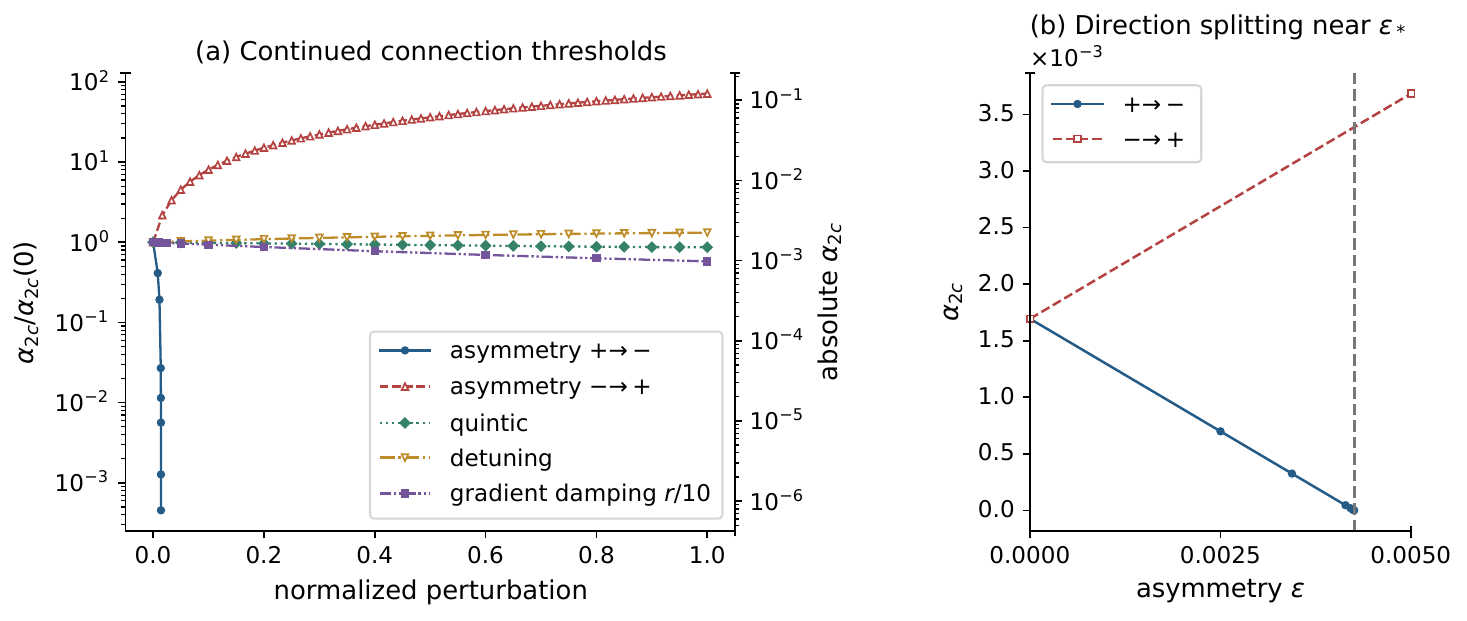}
\caption{Persistence of the tangency under potential, detuning, asymmetry and gradient damping. The normalized threshold is plotted against normalized perturbation, with the absolute damping scale at right. The second panel resolves the splitting of the two asymmetric front directions near the zero-damping event.}\label{fig:6}
\end{figure}

The quintic branch reaches $\epsilon=1$, where $V=(a/2)Y^2(1-Y^2)^2$ is bounded below with three minima; the organization therefore spans both the softened post-peak regime and a confining regularization. Detuning reaches $\epsilon=0.1$. Asymmetry separates the two front directions: the positive-to-negative fold reaches zero damping near $\epsilon_*\simeq0.00426$, while the reverse fold continues to $\epsilon=0.3$. Persistence of a single connection is thus distinct from persistence of the two-direction cycle that the horseshoe of Sec.~\ref{sec:5} requires (Fig.~\ref{fig:6}).

Gradient resistance $\gamma=r\alpha_2$ contracts spatial volume by $e^{-2\pi\gamma}$ per period. The thresholds follow $\alpha_{2c}+0.073\gamma_c\simeq\alpha_{2c}(0)$: at the load wavelength a gradient resistance acts like about 7\% of an equal displacement resistance, so the thresholds fall by 1\%, 7\% and 42\% for $r=0.1,1,10$. Both front directions still form a transverse cycle at half of each threshold. The tangency mechanism therefore survives the transition from volume preservation to contraction, the setting of dissipative chaotic scattering \cite{MotterLai2002}.

\section{Homoclinic chaos of traveling shapes}\label{sec:5}

\subsection{Two proved homoclinic profiles}\label{sec:5.1}

\textbf{Theorem 2 (computer-assisted proof, C).} For the cubic profile equation with $P=1+a$, $\gamma=0$ and the exact rational parameters $a=3/10$, $q=1119/4000$, $\alpha_2=1/10$, the phase-zero period map has a hyperbolic periodic point $p_+$ with unstable/stable dimensions 1/3 and a nontrivial transverse homoclinic orbit to it. Some iterate of the map has a hyperbolic invariant set conjugate to the two-sided shift on two symbols. The wave-normalized damping is exactly $\zeta=1/26$.

\textbf{Theorem 3 (computer-assisted proof, nominal CNT point).} The same conclusion holds at the exact terminating decimals $a=0.14982174287690375$, $q=0.026607142857$, $\alpha_2=0.0016934640486515663$, $\gamma=0$, with $P=1+a$ and $\zeta\simeq0.0736\%$.

Validated integration encloses the profile flow along the complete connecting orbit, and genuine invariant graphs give its asymptotic ends; Appendix A outlines the argument. The Smale--Birkhoff homoclinic theorem then supplies the horseshoe \cite{Teschl2012}.

\textbf{Corollary (positive spatial entropy).} At either point there is a compact $\mathcal P$-invariant set $K$ and an integer $m\ge1$ such that
\[
h_{\rm top}(\mathcal P|_K)\ge\frac{\log2}{m}>0.
\]

The homoclinic theorem gives a two-symbol shift for $\mathcal P^m$ on a compact set $K_0$; $K=\bigcup_{j=0}^{m-1}\mathcal P^jK_0$ and the iteration law for entropy give the bound. One period corresponds to the physical length $\ell=2\pi/\mu$, so the bound per unit length is $\mu\log2/(2\pi m)$.

In this sense the traveling profiles exhibit homoclinic chaos in space. On $K$, complete profiles locked to the same load are coded by arbitrary bi-infinite sequences of localized excursions and waits near the far field: periodic codes give periodic defect trains, nonperiodic codes give aperiodic defect sequences, and nearby codes separate along the beam. The chaos concerns shapes in the moving frame, at fixed load, speed and damping.

\begin{figure}[pos=!tbp]
\centering
\includegraphics[width=\textwidth,height=0.43\textheight,keepaspectratio]{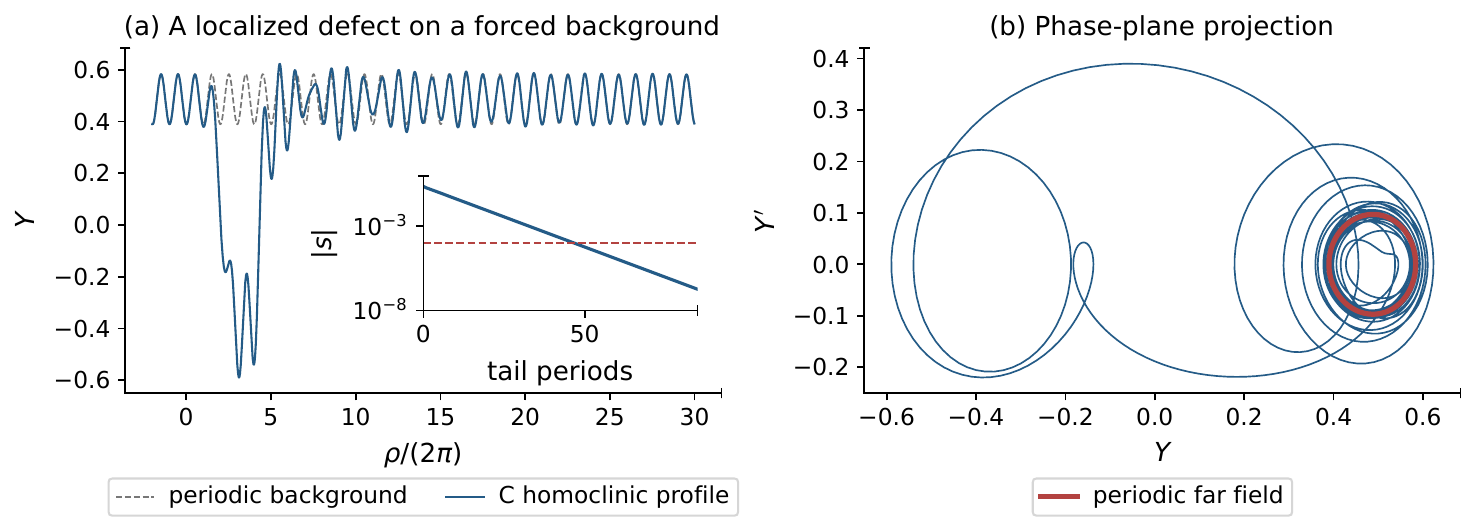}
\caption{The C homoclinic profile, its positive periodic far field and its phase-plane projection. The tail inset shows the decay of the stable coordinate toward the far field. The curve reconstructs the orbit established in Theorem 2.}\label{fig:7}
\end{figure}

Figure~\ref{fig:7} shows the proved profile at C. Its weak stable multiplier has modulus about 0.85, so the oscillatory tail decays by a factor $e$ over about six load wavelengths, $L_e\simeq38/\mu$. For a weak mode with $-\log|\nu_s|\simeq b\alpha_2$ the tail length grows as $L_e\sim2\pi/(\mu b\alpha_2)$, inversely to the damping: the nominal point, two orders of magnitude less damped, has a tail of about 300 periods. Figures 7--11 therefore display the chaotic structure at C, where all scales are visible on one beam segment; the nominal point satisfies the same theorem.

\subsection{Where chaos begins: the damping boundary}\label{sec:5.2}

\begin{figure}[pos=!tbp]
\centering
\includegraphics[width=\textwidth,height=0.43\textheight,keepaspectratio]{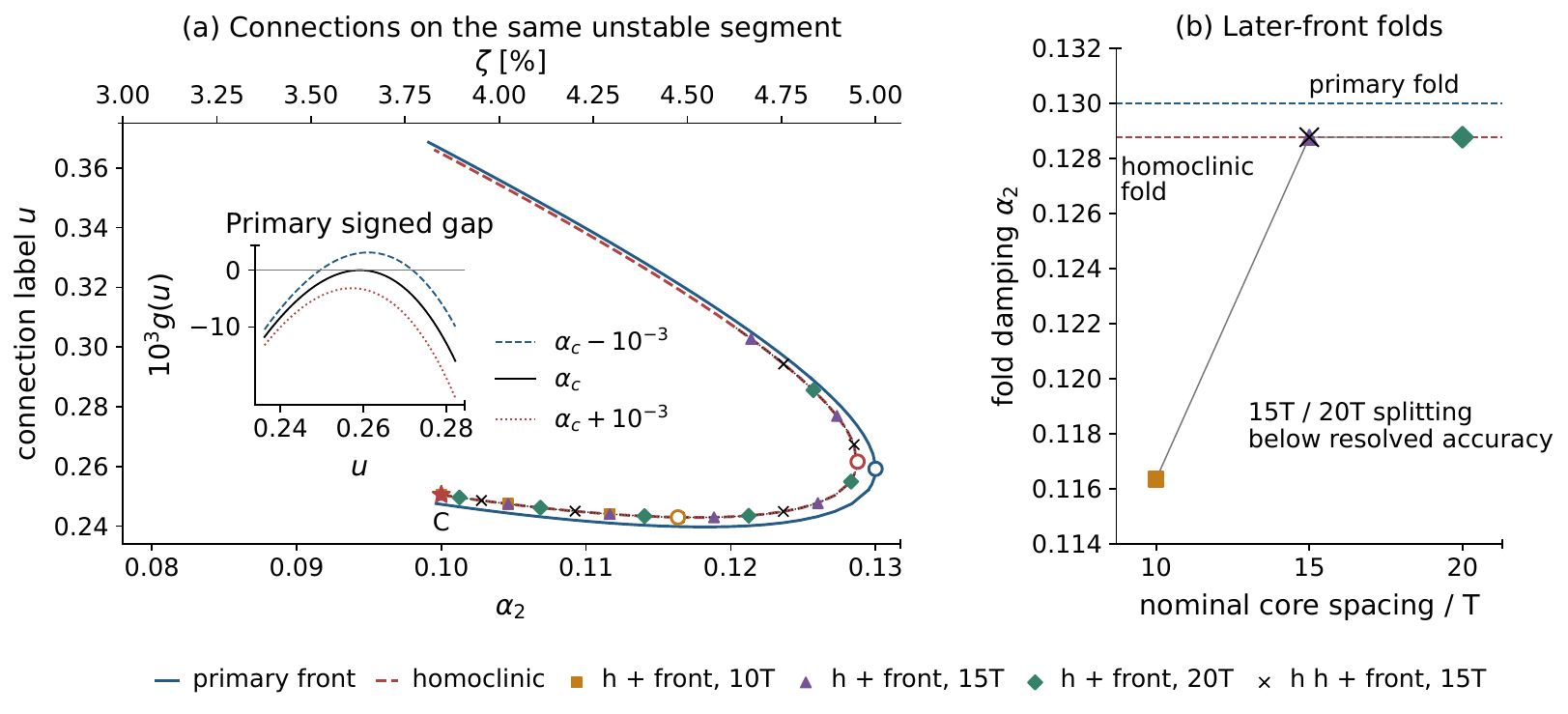}
\caption{Connection families at C: (a) source labels of the continued profiles and the primary signed gap; (b) fold thresholds versus nominal core spacing. The star marks the proof point. Zeros of the signed gap in (a) are intersections of the unstable manifold of the positive far field with the stable manifold of the negative one; their merging is the tangency that closes the transport window. Open circles mark the resolved folds.}\label{fig:8}
\end{figure}

Keeping the C load and stiffness fixed, continuation in damping follows the primary fronts, the homoclinic branch through the proof point and composite profiles with one or two excursions followed by a front (Fig.~\ref{fig:8}). Three damping values organize the result, $\zeta=3.85\%<4.95\%<5.00\%$ ($\alpha_2=0.1$, 0.1288 and 0.1300). The first is the proof point. The second is the fold of the homoclinic branch. Between them the continued homoclinic intersection remains transverse, so the horseshoe built on the proved orbit persists, and at the fold it disappears through a quadratic homoclinic tangency. An independent code reproduces this fold (Table~\ref{tab:4}). Along the load the fold runs parallel to the front threshold, so the band in which the horseshoe is gone but fronts are still closed keeps a width of about 0.05 percentage points of $\zeta$. The third is the front threshold, where the zeros of the signed gap merge and transport between the foundation states closes. For the family of the proof, homoclinic chaos therefore extends in damping up to $\zeta\simeq4.95\%$, while the front threshold at $\zeta\simeq5.00\%$ marks the separate opening of transport; the two boundaries are close but distinct.

A profile with one excursion followed by a front at nominal spacing 10T folds earlier, at $\zeta\simeq4.48\%$, because its closely spaced defects interact through their tails; at 15T and 20T spacing this interaction has decayed and the composites fold together with the homoclinic family. Reducing damping thus opens successive families of complete traveling shapes with different sequences of departure, return and transition, and these families are the building blocks of the coding of Sec.~\ref{sec:5.1}.

\subsection{Exit channels on the unstable manifold}\label{sec:5.3}

\begin{figure}[pos=!tbp]
\centering
\includegraphics[width=\textwidth,height=0.76\textheight,keepaspectratio]{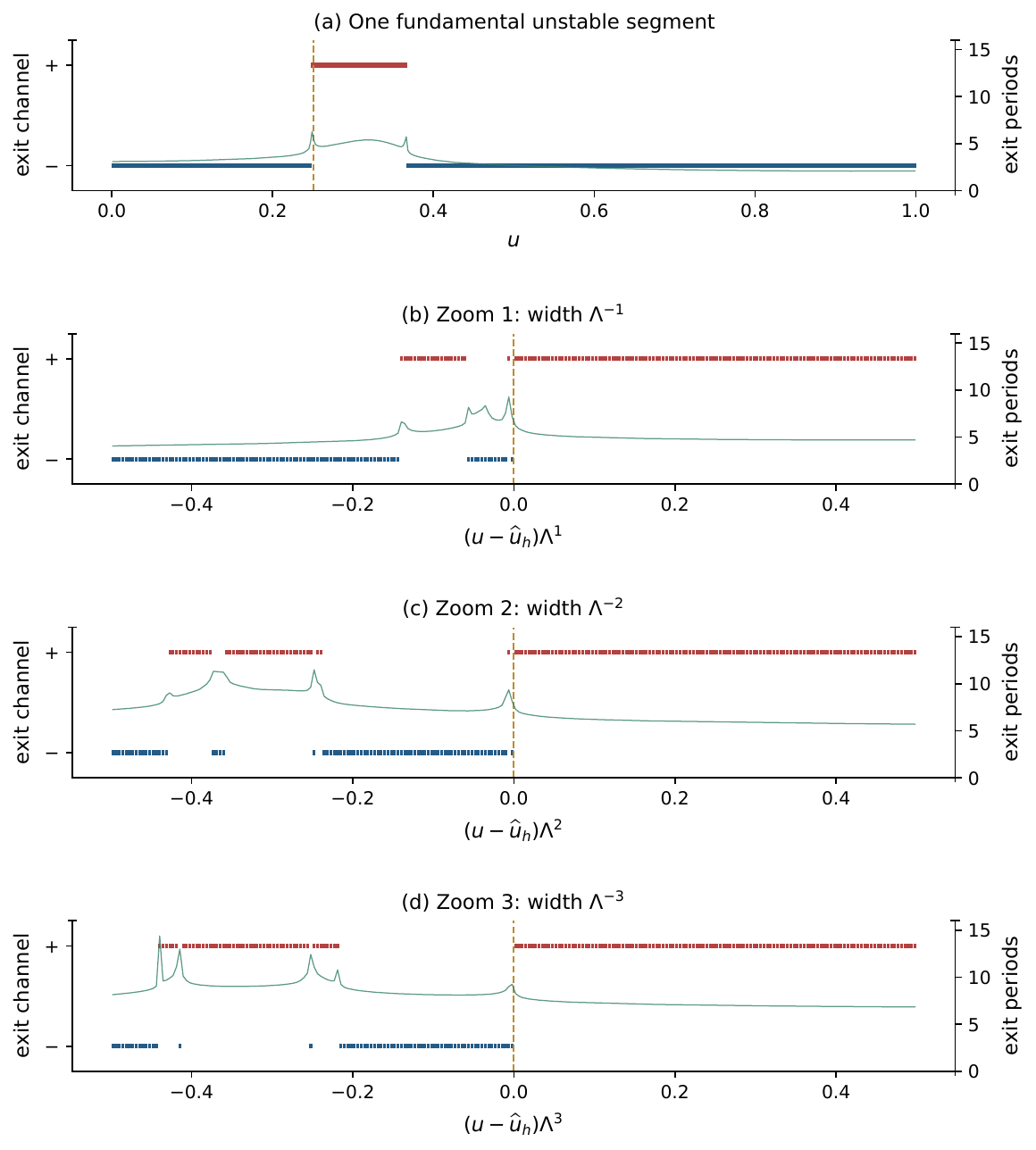}
\caption{Exit channels (marks at the $+$ and $-$ levels, left axis) and exit distances (thin curve, right axis) on one unstable segment at C and three successive zooms of width $\Lambda^{-j}$ about the homoclinic label $\widehat u_h$ (dashed). The channel pattern repeats on every scale.}\label{fig:9}
\end{figure}

The horseshoe organizes the fate of every profile that leaves the positive far field. Figure~\ref{fig:9} follows a fundamental segment of $W^u(Y_+)$ at C: each label exits either toward the positive or toward the negative side, after a finite distance. Successive magnifications about the proved homoclinic label, each by the unstable multiplier $\Lambda\simeq44$, reproduce the alternation of channels on ever finer scales. A label at distance $|u-\widehat u_h|$ from the homoclinic label spends $-\log|u-\widehat u_h|/\log\Lambda$ periods near the far field before leaving: the closer the entry state to the homoclinic one, the longer the localized defect waits before its next excursion.

\subsection{Realized itineraries: defect sequences and trains}\label{sec:5.4}

\begin{figure}[pos=!tbp]
\centering
\includegraphics[width=\textwidth,height=0.76\textheight,keepaspectratio]{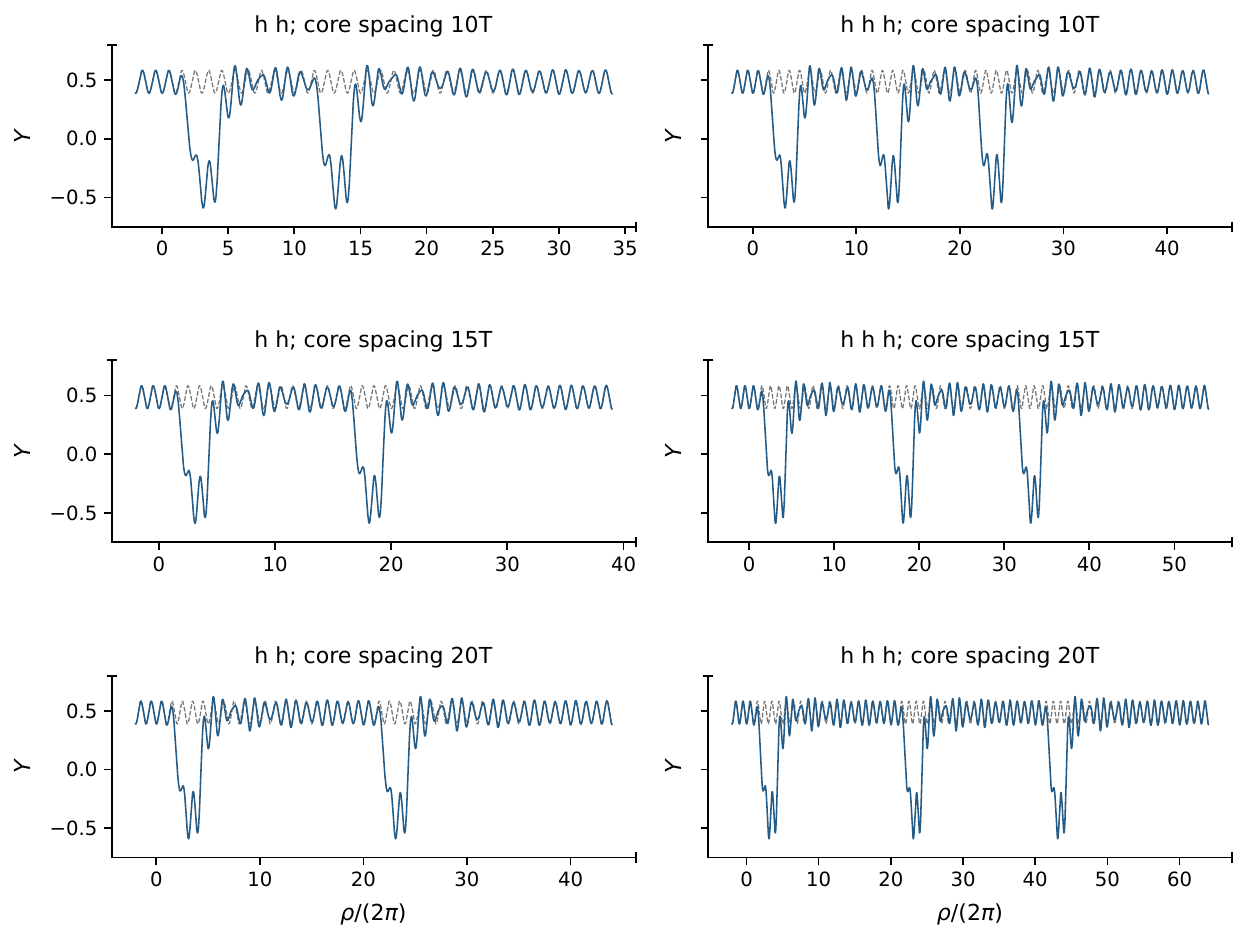}
\caption{Profiles with two and three localized defects at C, for core separations of 10, 15 and 20 periods. Each panel contains a separately solved profile and the periodic far field.}\label{fig:10}
\end{figure}

At the same parameters, profiles with two and three localized defects were obtained for core separations of 10, 15 and 20 periods (Fig.~\ref{fig:10}). Each realizes a finite word of excursions separated by waits, at the same load, speed and damping.

\begin{figure}[pos=!tbp]
\centering
\includegraphics[width=\textwidth,height=0.76\textheight,keepaspectratio]{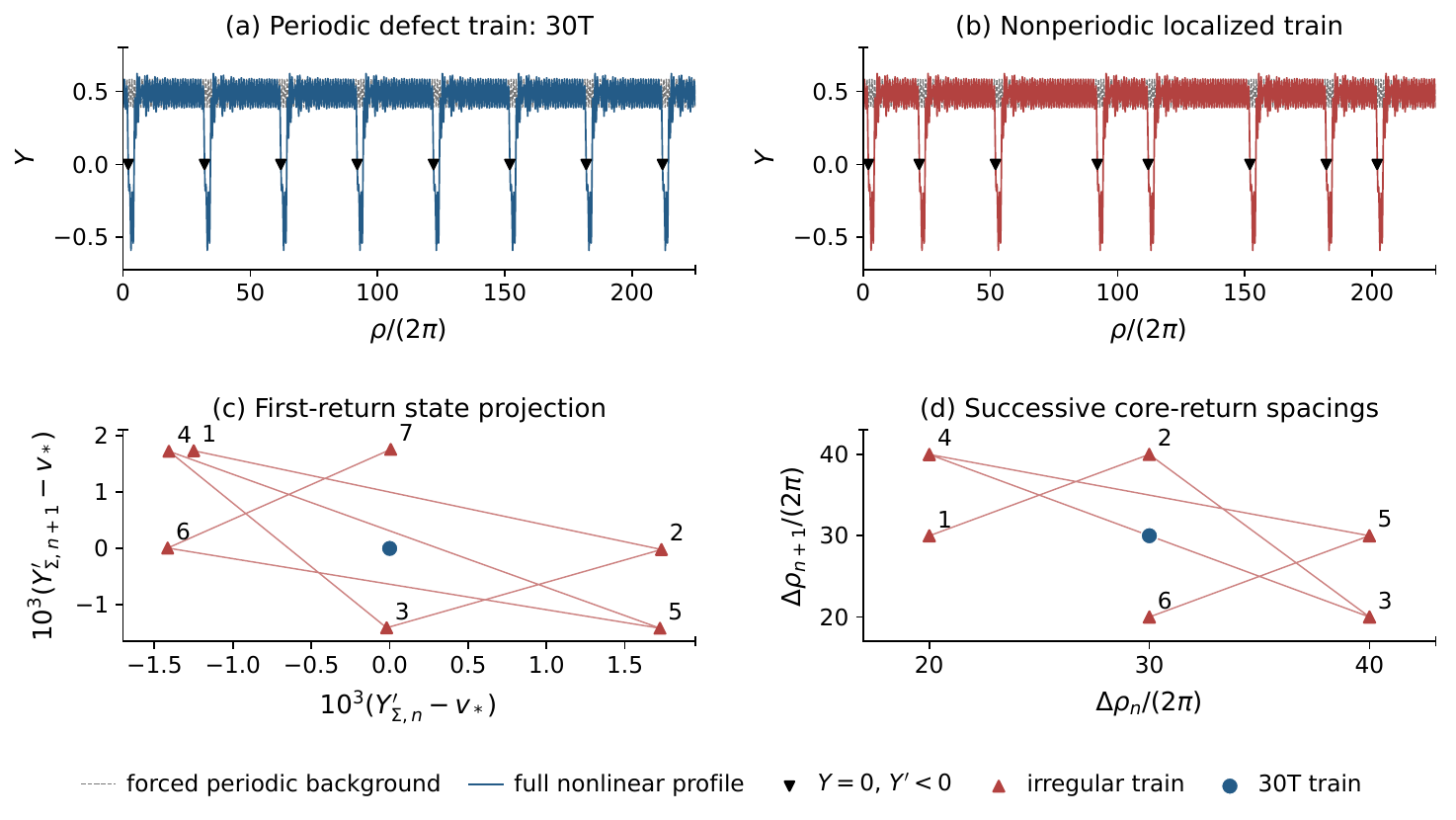}
\caption{Periodic and nonperiodic organization at C. (a,b) The 30T train and an eight-defect localized sequence; triangles mark downward zero crossings. (c,d) Consecutive crossing velocities and core spacings; numbers give the visit order. The periodic train has a fixed return; the eight-defect sequence is a finite segment of an aperiodic itinerary.}\label{fig:11}
\end{figure}

Periodic codes appear as defect trains. Spatially periodic profiles with one excursion per cycle exist with least periods of 20, 30 and 40 load periods; Fig.~\ref{fig:11} shows the 30T train. All three are spatial saddles, with one unstable and three stable multipliers, as periodic orbits of the hyperbolic set must be. A nonperiodic code appears as an eight-defect localized sequence with waits of 20, 30, 40, 20, 40, 30 and 20 periods. Its actual spacings differ from the nominal waits by less than 0.01 period: the defects interact only weakly, through their oscillatory tails, at fixed load. At the downward zero crossings the train returns to one state, while the aperiodic sequence visits distinct states in order.

\subsection{Sensitivity and growth of distinguishable shapes}\label{sec:5.5}

\begin{figure}[pos=!tbp]
\centering
\includegraphics[width=\textwidth,height=0.43\textheight,keepaspectratio]{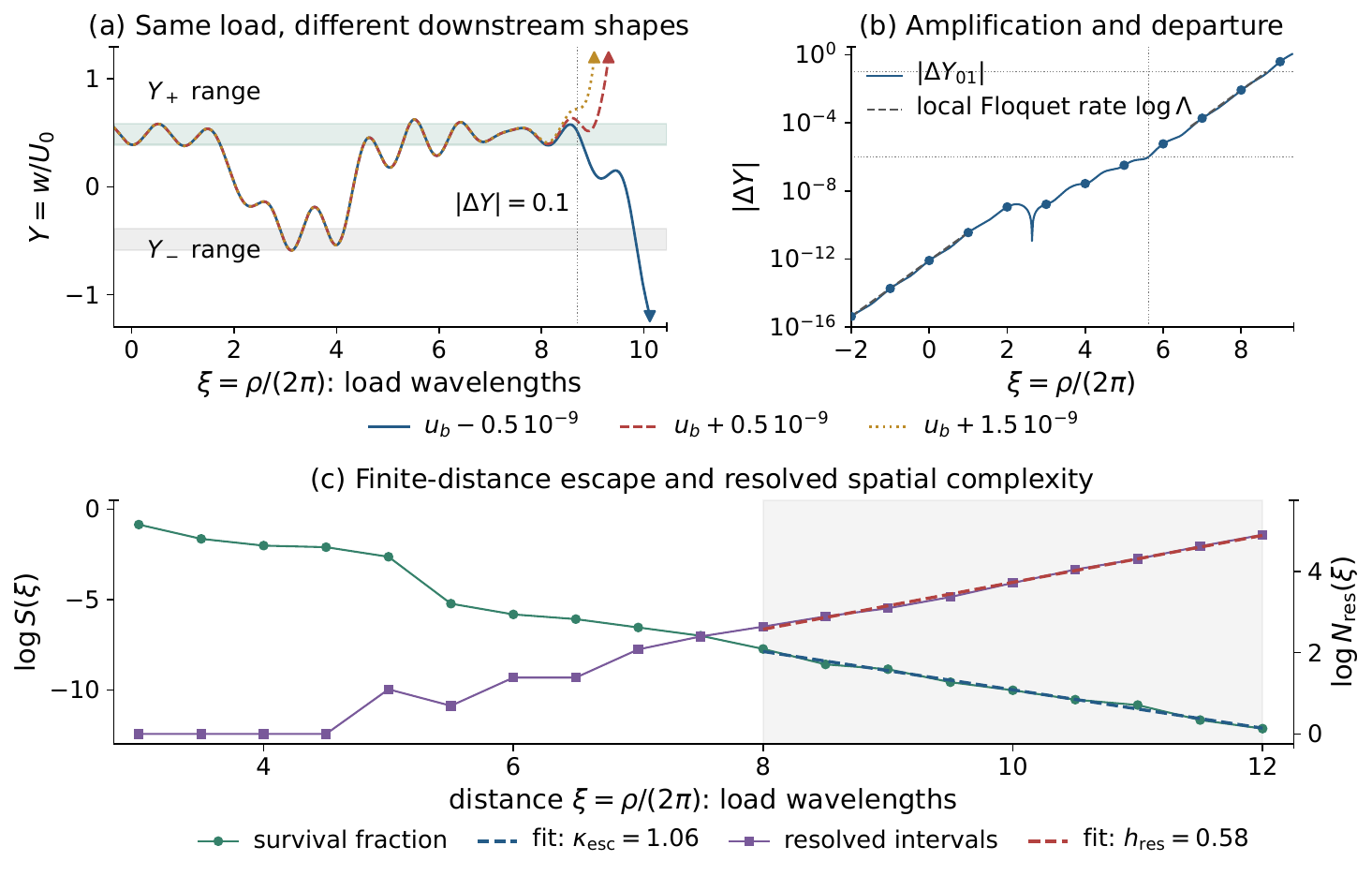}
\caption{Shape sensitivity and finite-distance complexity at C. (a) Entry labels spaced by $10^{-9}$ give opposite downstream departures. (b) Their displacement difference grows from $10^{-9}$ to the size of the defect within about nine wavelengths; dashed segments show the local Floquet rate. (c) Natural logarithms of the surviving fraction and of the number of distinguishable label intervals on one unstable segment; dashed fits use 8--12 wavelengths.}\label{fig:12}
\end{figure}

Nearby codes separate along the beam. Three profiles leave the positive far field with entry labels $10^{-9}$ apart, at identical load, speed and damping (Fig.~\ref{fig:12}(a,b)). All complete one negative excursion and return toward the positive far field; then one makes a second negative departure while the other two leave on the positive side, about ten load wavelengths downstream. Near the source their difference grows by the factor $\Lambda\simeq44$ per wavelength; the intervening excursion changes this rate only slightly. The local multiplier thus fixes the separation of traveling shapes, and the nonlinear excursion selects which itinerary follows.

The growth of distinguishable shapes is measured on one unstable segment of entry labels. Let $S(\xi)$ be the fraction of labels that remain near the foundation states up to $\xi$ load wavelengths, and $N_{\rm res}(\xi)$ the number of separate label intervals in that surviving set. Beyond the initial excursion (Fig.~\ref{fig:12}(c)),
\[
S(\xi)\simeq C_s e^{-\kappa_{\rm esc}\xi},\qquad
N_{\rm res}(\xi)\simeq C_n e^{h_{\rm res}\xi},\qquad
\kappa_{\rm esc}\simeq1.06,\quad h_{\rm res}\simeq0.58,
\]
per load wavelength. The surviving entry states become fewer while their distinguishable families multiply, by a factor about 1.78 per added wavelength. The rate $h_{\rm res}$ is the finite-distance counterpart of the positive topological entropy of the corollary: the number of distinct traveling shapes compatible with the same load grows exponentially with the length of beam over which they are followed.

\section{Discussion}\label{sec:6}

The solutions are shapes stationary relative to the distributed load. In physical coordinates a localized defect and its oscillatory far field travel together at speed $c$. A front joins distinct periodically loaded foundation states; a homoclinic profile produces a local departure followed by return to the same state. The horseshoe establishes infinitely many spatial itineraries and therefore multiplicity of complete traveling profiles at the same fixed load, realized as defect sequences, defect trains, sensitivity to the entry state and exponential growth of distinguishable shapes. For the family of the proof this homoclinic chaos persists at positive damping up to $\zeta\simeq4.95\%$, while front transport opens at $\zeta\simeq5.00\%$.

Damping plays the decisive role in this picture. It splits the central Floquet pairs outward (Proposition 1), it preserves spatial volume so that no profile is attracted (Theorem 1), and its value orders the connection families: decreasing damping first opens front transport, then the homoclinic family and the composite profiles. The same resistance that dissipates energy in time thereby creates and organizes spatial complexity.

Spatial existence and temporal stability are distinct properties. A Floquet--Bloch analysis at C finds temporally growing modes for the 20T, 30T and 40T trains and for the periodic far field $Y_+$ itself, consistent with the post-peak, softened foundation state. The traveling shapes therefore describe the steady patterns compatible with the moving load, and finite supported structures require their own temporal analysis.

The map places the mechanism on a family of long structures. For a beam, rail, tube or floating plate, the source speed ratio fixes $a$, $q$ converts to load amplitude through $K_LU_0$, and $\mu$ sets the spatial extent. Applying the thresholds to a particular structure requires its local softening law, distributed co-moving load and damping in the groups of Sec.~\ref{sec:2.1}. Further questions include temporal stability across parameter families and of localized defects, homoclinic cascades near a Hamiltonian saddle-center \cite{MielkeHolmesOReilly1992} and homoclinic localization in reversible systems \cite{Champneys1998}, calibrated constitutive regularization, and finite-length matching to specified supports.

\appendix

\section{Computer-assisted proof of Theorems 2 and 3}\label{app:A}

The proofs follow the validated connecting-orbit methodology \cite{BergSheombarsing2020}. Let $z=(v,s)$ be one unstable and three stable coordinates about the hyperbolic periodic point, and let $F$ denote the centered period map. Cone estimates produce genuine local graphs $s=h_u(v)$ of $W^u$ and $v=h_s(s)$ of $W^s$ on explicitly checked domains. The homoclinic orbit at C is the zero of
\[
\mathcal F(z)=\bigl(s_0-h_u(v_0),\;
\{F(z_j)-z_{j+1}\}_{j=0}^{93},\;v_{94}-h_s(s_{94})\bigr),
\]
a chain of 95 nodes covering eight source periods, six core periods and 80 tail periods, with 380 unknowns. Taylor integration with explicit remainders and directed rounding encloses every map and its derivative. A fixed approximate inverse $\mathcal R$ gives, in a weighted product norm,
\[
\|\mathcal R\mathcal F(\bar z)\|_w<0.0626,\qquad
\sup_{B_w}\|I-\mathcal R D\mathcal F\|_w<0.5001.
\]

Since the sum is below one, the Banach fixed-point theorem gives a unique zero in the ball $B_w$, and invertibility of $D\mathcal F$ gives transversality of the intersection, because a common tangent of $W^u$ and $W^s$ would produce a kernel vector. The local stable graph covers radius $10^{-4}$ and the tail reaches stable norm $4.1\times10^{-7}$ after 80 periods, so the graph establishes convergence for the entire remaining tail. The nominal point uses the same construction with 2019 nodes, reflecting its slower tail contraction. A repetition with twice the integration steps and an exact rational check of all saved inequalities confirm the C bounds, and an independent rigorous integrator (CAPD \cite{Kapela2021CAPD}) reproduces the periodic far field, its Floquet spectrum and the flow enclosures of the C chain. Substituting these independent enclosures of the maps and of their derivatives on the input balls into the contraction and transversality inequalities reproduces the proof at C, with $Y+Z<0.091$. Complete proof data and replay scripts are available from the author.

\section{Numerical continuation}\label{app:B}

Front thresholds are computed by shooting the unstable manifold of $Y_+$ to a fixed section near $Y_-$ and continuing the tangency conditions $g=g_u=0$ in $(\alpha_2,q)$ or $(\alpha_2,\epsilon)$. Connection families, multiple-defect profiles and periodic trains are solutions of multiple-shooting boundary-value problems for the period map; exit channels and escape statistics follow labels on a fundamental unstable segment to the section $|Y|=1.2$. Table~\ref{tab:4} summarizes the accuracy of the quantities used in the text.

\begin{table}[pos=!tbp]
\centering
\footnotesize
\setlength{\tabcolsep}{3pt}
\caption{Accuracy of the numerical results.}\label{tab:4}
\begin{tabular}{@{}p{29mm} p{30mm} p{92mm}@{}}
\toprule
\raggedright\textbf{Result} & \raggedright\textbf{Method} & \raggedright\textbf{Accuracy} \tabularnewline
\midrule
\raggedright Thresholds and map (Fig.~\ref{fig:5}) & \raggedright tangency continuation, 70 refined points & \raggedright threshold change under refinement below $6\times10^{-10}$; independent continuation code (MatContM \cite{NeirynckGovaertsKuznetsovMeijer2018}) agrees within $6.1\times10^{-10}$ relatively; Lin's-method collocation of the flow (AUTO-07p \cite{DoedelOldeman2021AUTO,KrauskopfRiess2008}) agrees within $2.7\times10^{-10}$ at two parameter points \tabularnewline
\raggedright Persistence (Fig.~\ref{fig:6}) & \raggedright continuation in $\epsilon$ and $r$ & \raggedright threshold change below $3\times10^{-12}$; width exponents within $3\times10^{-5}$ of 1/2 \tabularnewline
\raggedright Connection folds at C (Fig.~\ref{fig:8}) & \raggedright pseudo-arclength continuation of boundary-value problems & \raggedright folds resolved to $10^{-12}$ in $\alpha_2$; independent residuals below $5\times10^{-14}$; homoclinic fold reproduced by an independent code within $10^{-11}$ relatively \tabularnewline
\raggedright Defect profiles and trains (Figs.~\ref{fig:10} and \ref{fig:11}) & \raggedright Newton multiple shooting & \raggedright arithmetic and step changes below $4\times10^{-15}$; endpoint extension below $2\times10^{-14}$ \tabularnewline
\raggedright Channels, sensitivity, escape (Figs.~\ref{fig:9} and \ref{fig:12}) & \raggedright label sampling and adaptive refinement & \raggedright all exit labels preserved under arithmetic, step, horizon and source changes; fitted rates vary within 1.03--1.19 and 0.52--0.61 with the fitting window \tabularnewline
\bottomrule
\end{tabular}
\end{table}
\printcredits

\section*{Declaration of competing interest}

The author declares no known competing financial interests or personal relationships that could have appeared to influence the work reported in this paper.

\section*{Funding}

This research did not receive any specific grant from funding agencies in the public, commercial, or not-for-profit sectors.

\section*{Data availability}

The data that support the findings of this study, including the proof data and replay scripts, are available from the corresponding author upon reasonable request.

\section*{Declaration of generative AI and AI-assisted technologies in the manuscript preparation process}

During the preparation of this work the author used OpenAI ChatGPT to assist with writing and debugging the code, and Anthropic Claude to cross-check that code independently. Both tools helped to search and organize the literature and to edit the language of the manuscript. All figures were produced from computed data by the author's scripts; no figure or image was generated by an AI tool. The author designed the study, derived and verified all results, computations and computer-assisted proofs, checked every reference, reviewed and edited the content as needed, and takes full responsibility for the content of the published article.

\bibliographystyle{model1-num-names}
\bibliography{references}

\end{document}